\documentclass[aps,pra,twocolumn,superscriptaddress,longbibliography,nofootinbib]{revtex4-2}

\usepackage[T1]{fontenc}
\usepackage{amsmath,amssymb,amsfonts,amsthm}
\usepackage{mathtools}
\usepackage{bm}
\usepackage{graphicx}
\usepackage{booktabs}
\usepackage{xcolor}
\usepackage[colorlinks=true,linkcolor=blue,citecolor=blue,urlcolor=blue]{hyperref}

\graphicspath{{figures/}}

\newcommand{\ket}[1]{\lvert #1\rangle}
\newcommand{\bra}[1]{\langle #1\rvert}
\newcommand{\braket}[2]{\langle #1\vert #2\rangle}
\newcommand{\expval}[1]{\langle #1\rangle}
\newcommand{\dd}{\mathrm{d}}

\newcommand{\dg}{^{\dagger}}
\newcommand{\lnpe}{\ln(\pi e)}

\begin{document}

\title{Entropic uncertainty relations incorporating position-momentum correlations}

\author{Stephen P. Walborn}
\email{swalborn@udec.cl}
\affiliation{Departamento de F\'{i}sica, Universidad de Concepci\'on, 160-C Concepci\'on, Chile}
\affiliation{Millennium Institute for Research in Optics, Universidad de Concepci\'on, 160-C Concepci\'on, Chile}

\author{Nicolas J. Cerf}
\email{nicolas.cerf@ulb.be}
\affiliation{Centre for Quantum Information and Communication, \'Ecole polytechnique de Bruxelles,
Universit\'e libre de Bruxelles, 1050 Brussels, Belgium}

\date{\today}

\begin{abstract}
The Bia\l ynicki-Birula and Mycielski (BBM) uncertainty relation is the entropic counterpart to the variance-based Heisenberg relation. Like the latter, it is saturated only by pure Gaussian states with no position-momentum correlations, in contrast to the Schr\"odinger--Robertson relation, which admits all pure Gaussian states as minimum-uncertainty states. To recover such a desirable feature within an entropic formulation, Hertz, Jabbour, and Cerf (HJC) proposed incorporating position-momentum correlations in the BBM relation by adding a correction term that depends on the covariance matrix of the state. Here, we derive an upper bound on this correction term, expressed as a function of the smallest variance over all quadratures of the form $(a\hat x\pm\hat p/a)/\sqrt2$. This bound follows from the position-momentum mutual information of pure Gaussian states whose covariance ellipse fits within that of the state under consideration. Using the BBM relation for rotated quadratures, we also prove a lower bound on the largest admissible correction term, which falls short of the upper bound by less than $\ln(5/4)$. Assuming the admissible correction term may reach its upper bound, the resulting entropic uncertainty relation is saturated by all pure Gaussian states, implies the Schr\"odinger--Robertson relation, and features a concave uncertainty functional. It therefore holds for arbitrary mixtures of Gaussian states and corrects the earlier conjectured HJC relation, with which it coincides for pure Gaussian states.  Based on numerical tests, we conjecture that this revised entropic uncertainty relation incorporating $x$--$p$ correlations holds for all states, in which case it is optimal: no stronger relation of this form exists.
\end{abstract}

\maketitle

\section{Introduction}
\label{sec:intro}

Entropic uncertainty relations bound the sum of entropies of the outcome distributions
of incompatible measurements. For the position $x$ and momentum $p$ quadratures of a single bosonic mode, the relation of Bia\l ynicki-Birula and Mycielski (BBM) \cite{BBM1975} reads
\begin{equation}
h(x)+h(p)\ge\lnpe ,
\label{eq:bbm}
\end{equation}
where $h(\cdot)=-\int f(\cdot)\ln f(\cdot)$ denotes the Shannon differential entropy of probability density $f(\cdot)$ \cite{CoverThomas2006} and we set $\hbar=1$. Relation \eqref{eq:bbm} is the basis of entropic criteria to detect entanglement and Einstein-Podolsky-Rosen steering in continuous variables
\cite{WTSTM2009,Walborn2011,Schneeloch2013,Toscano2015,CavalcantiSkrzypczyk2017,Uola2020}, and it was used to show that continuous-variable quantum key distribution is secure against individual non-Gaussian attacks \cite{GrosshansCerf2004}. Entropic uncertainty relations that account for an observer with a quantum memory \cite{Berta2010,FrankLieb2013,Furrer2014} lead to key distribution with composable and one-sided device-independent security \cite{Furrer2012,Gehring2015}.  Entropic uncertainty relations and their applications are reviewed in Refs.~\cite{WehnerWinter2010,Bialynicki-Birula2011,Coles2015,HertzCerf2019,Dodonov2025}.

 Relation \eqref{eq:bbm} is saturated by the pure Gaussian states whose principal axes are aligned with $x$ and $p$, exactly like the Heisenberg relation, $\sigma_x^2 \sigma_p^2 \ge \frac14$, where $\sigma_x^2$ ($\sigma_p^2$) is the variance of the $x$ ($p$) quadrature.  Here we consider  $[\hat x,\hat p]=i$, so that the vacuum state has $\sigma_x^2=\sigma_p^2=\frac12$. Hence, a squeezed state with tilted axes saturates neither the BBM relation \eqref{eq:bbm} nor the Heisenberg relation, even though it remains a minimum-uncertainty state of the Schr\"odinger--Robertson relation~\cite{Schrodinger1930,Robertson1929}, $\det\gamma\ge\frac14$, where
\begin{equation}
\gamma=\begin{pmatrix}\sigma_x^2&\sigma_{xp}\\ \sigma_{xp}&\sigma_p^2\end{pmatrix}
\end{equation}
is the covariance matrix and 
$\sigma_{xp}=\tfrac12\expval{\{\hat x,\hat p\}}-\expval{\hat x}\expval{\hat p}$ is the covariance of $x$ and $p$. In order to obtain an entropic uncertainty relation that recovers the desirable features of the Schr\"odinger--Robertson relation, Hertz, Jabbour and Cerf~\cite{HJC2017} proposed the relation
%\begin{equation}
%F:=h(x)+h(p)-\frac12\ln\frac{\sigma_x^2\sigma_p^2}{\det\gamma}\;\ge\;\lnpe.
%\label{eq:hjc}
%\end{equation}
\begin{equation}
h(x)+h(p)\;\ge\;\lnpe + I_G(\gamma),
\label{eq:hjc}
\end{equation}
where the correction term is the mutual information
$I_G(\gamma)=\frac12\ln(\sigma_x^2\sigma_p^2/\det\gamma)\ge 0$ of a classical Gaussian distribution of $x$ and $p$ with covariance matrix $\gamma$. Crucially, relation \eqref{eq:hjc} is saturated by all pure Gaussian states. The correction term $I_G(\gamma)$, which accounts for $x$--$p$ correlations, appears reasonable when expressing relations \eqref{eq:bbm} and \eqref{eq:hjc} in terms of entropy powers $N_x=e^{2h(x)}/(2\pi e)$ and $N_p=e^{2h(p)}/(2\pi e)$; $N_x$ is the variance of the Gaussian distribution with the same entropy as the distribution of $x$, and likewise for $N_p$~\cite{DemboCoverThomas1991}. Indeed,
the BBM relation reads $N_xN_p\ge\frac14$, which is the Heisenberg relation where variances are replaced by entropy powers.  Similarly, relation \eqref{eq:hjc} is recovered by making the same substitution in the Schr\"odinger--Robertson relation $\det\gamma=\sigma_x^2\sigma_p^2(1-r^2)\ge\frac14$, where $r=\sigma_{xp}/(\sigma_x\sigma_p)$ is the correlation coefficient, which yields $N_xN_p(1-r^2)\ge\frac14$~\cite{HJC2017}. Note that the correction term in Eq.~\eqref{eq:hjc} depends only on $r$, that is, $I_G(\gamma)=-\frac12\ln(1-r^2)$.

Relation \eqref{eq:hjc} was proven conditionally on some assumptions and supported by numerical tests.  It was extended to $n$ modes \cite{HJC2017}, to two arbitrary vectors of quadratures \cite{HertzThesis,HertzCerf2019}, and to an entropic entanglement criterion \cite{HertzThesis}, and it underlies a conjectured relation for an arbitrary number of quadratures \cite{HertzCerf2019}. Other refinements of the Schr\"odinger--Robertson relation also account for the mixedness or non-Gaussianity of the state
\cite{MandilaraCerf2012,MKC2014,DdGP2019,BaekNha2018}. We stress that finding an entropic relation that takes the $x\mathrm{-}p$ correlations into account could strengthen each of the applications of relation \eqref{eq:bbm} listed above.

In this paper, we revisit this question after realizing that the correction term $I_G$ is too large for certain states, so that relation~\eqref{eq:hjc} can be invalidated by some suitably chosen counterexamples (see Appendix \ref{app:counter}). We then ask by how much the lower bound in the BBM relation can be raised by adding a correction term that depends only on the covariance matrix $\gamma$. To understand the problem, it is instructive to examine the effect of random displacements. Displacing a state by a distance
$t$ along both the $x$ and $p$ directions in phase space with a small probability $\lambda$ adds a contribution $\propto \lambda t^2$ to the covariance matrix, whereas the entropies of $x$ and $p$ increase only by a small amount, which vanishes as $\lambda \to 0$. In other words, rare and distant components of a mixed state may give rise to arbitrarily large correlations at a vanishing entropic cost, so their contributions should \textit{not} translate into an increase of the correction term to the BBM relation. Hence, since any such random mixing of displacements may not yield a correction term that exceeds that of a pure Gaussian state, we obtain an upper bound on any admissible correction term given by $G(\delta_-)$, where 
\begin{equation}
G(z)=\ln\left(\tilde{z}+\frac{1}{4\tilde{z}}\right), \qquad \mathrm{with~} \tilde{z}=\min\{z,1/2\},
\end{equation}
and $\delta_-=\sigma_x\sigma_p-|\sigma_{xp}|$ is the smallest variance of a quadrature of the form $(a\hat x\pm\hat p/a)/\sqrt2$. As we shall see, $G(\delta_-)$ is the smallest possible value of the mutual information $I_G(x{:}p)$ over all pure Gaussian states whose covariance ellipse fits within that of the state under consideration.  

This upper bound $G(\delta_-)$ on any admissible correction term is the main result of Sec.~\ref{sec:corr}. It remains, however, to determine whether the \textit{largest} admissible (i.e., optimal) correction term is allowed to reach $G(\delta_-)$  or must lie strictly below it. We partially answer this question in the same section by deriving a lower bound on the optimal correction term, which depends only on $\gamma$, namely 
\begin{equation}
L(\gamma)=\max\{0,P(\gamma)\}  ,\quad \mathrm{with~} P(\gamma)=\ln\left(\frac{\sigma_x\sigma_p}{2\det\gamma}\right).
\end{equation}
In other words, we prove that the uncertainty relation
\begin{equation}
h(x)+h(p)\ge\lnpe+L(\gamma)
\end{equation}
holds for all states. This relation is saturated by all
pure Gaussian states and implies the Schr\"odinger--Robertson relation. However, it turns out that $L(\gamma)<G(\delta_-)$ whenever $\det\gamma>\frac14$ and $\delta_-<\frac12$, which leaves an interval of possible values for the optimal correction term; the width of this interval is nevertheless limited to $\ln(5/4)$. 

In Sec.~\ref{sec:conjecture}, we conjecture that the
optimal correction term coincides with the upper bound $G(\delta_-)$. Accordingly, we propose the revised uncertainty relation
\begin{equation}
h(x)+h(p)\ge\lnpe+G(\delta_-),
\label{eq:propose}
\end{equation}
which is saturated by all pure Gaussian states and implies the Schr\"odinger--Robertson relation, like relation~\eqref{eq:hjc}. The uncertainty functional $h(x)+h(p)-G(\delta_-)$ is concave in the state, so that relation~\eqref{eq:propose} holds for every mixture of Gaussian states without further assumptions, and a proof for all states only requires considering pure non-Gaussian states, which we test numerically in Sec.~\ref{sec:numerics}. If it holds, no stronger relation of this form exists.

Since $I_G(\gamma)>G(\delta_-)$ for every covariance matrix with $\sigma_{xp}\neq0$ other than those of pure Gaussian states, there exist states with any each such covariance matrix that violate relation \eqref{eq:hjc} (see Sec.~\ref{sec:hjc} and Appendix~\ref{app:counter}). We therefore propose relation \eqref{eq:propose} as a replacement for \eqref{eq:hjc}. The prospects of this conjectured entropic uncertainty relation, incorporating $x$--$p$ correlations, are discussed in Sec.~\ref{sec:conclusion}.

\section{Covariance-dependent correction term in the BBM relation}
\label{sec:corr}

For any pure Gaussian state, $\det\gamma = 1/4$, so that $h(x)+h(p)=\lnpe+\ln(2\sigma_x\sigma_p)$ and
$I_G=\ln(2\sigma_x\sigma_p)$, hence $I_G$ is exactly the entropy excess due to the correlation between $x$ and $p$. Therefore, any admissible correction term added to the lower bound of the BBM relation~\eqref{eq:bbm} that depends on the covariance matrix $\gamma$ cannot be larger than $I_G(\gamma)$. The question is how large it can be for covariance matrices of any other states. For a given physical covariance matrix $\gamma$ (that is, $\det\gamma\ge\frac14$), let
\begin{equation}
B(\gamma)=\inf_{\rho:\,\gamma(\rho)=\gamma}\big[h(x)+h(p)\big]-\lnpe
\label{eq:B}
\end{equation}
be the infimum of the entropy excess, relative to $\lnpe$, among all states $\rho$ whose covariance matrix is $\gamma$. Adding a correction term $C(\gamma)$ to Eq. \eqref{eq:bbm} gives a valid uncertainty relation $h(x)+h(p)\ge\lnpe+C(\gamma)$ provided $C(\gamma)\le B(\gamma)$ for every $\gamma$, so that $B(\gamma)$ is the \textit{largest} admissible correction term. The BBM relation~\eqref{eq:bbm} states that $B(\gamma)\ge 0$ (with equality for the covariance matrices of pure
Gaussian states with no $x$--$p$ correlations), whereas relation~\eqref{eq:hjc} would state that $B(\gamma)\ge I_G(\gamma)$ (with equality for the covariance
matrices of pure Gaussian states). However, the counterexamples exhibited in Appendix~\ref{app:counter} imply that $B(\gamma) < I_G(\gamma)$for some $\gamma$, contradicting~\eqref{eq:hjc}. In the rest of this section, we will derive a family of upper bounds on $B(\gamma)$ and then determine the lowest one, namely $G(\delta_-)$, resulting in the proof that $B(\gamma) \leq G(\delta_-)$. Furthermore, we will show that the largest admissible correction term $B(\gamma)$ is bounded from below by $L(\gamma)$, so that $B(\gamma)$ lies in an interval of width
$G(\delta_-)-L(\gamma)\le\ln(5/4)$. In the next section, we conjecture that $B(\gamma) = G(\delta_-)$, which leads to our proposed uncertainty relation, Eq.~\eqref{eq:propose}.

\subsection{Covariance-dependent upper bounds on $B(\gamma)$}
\label{sec:upper}

\begin{figure}[t]
\centering
\includegraphics[width=\columnwidth]{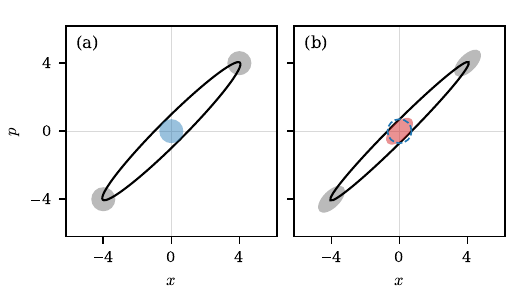}
\caption{Covariance ellipses (black) of equal mixtures of two pure Gaussian states (gray)
centered at $\pm(t,t)$, $t=4$. (a) Coherent states, the mixture $\rho_t$ of
Appendix~\ref{app:mixed}. The cat state of Appendix~\ref{app:cat} has the same ellipse to within
$10^{-12}$. The vacuum (blue) fits inside and touches it, so that $\delta_-=\frac12$ and
$G(\delta_-)=0$, while $I_G(\gamma)=1.41$. (b) States squeezed along the antidiagonal, with
variances $\frac14$ and $1$ along the two diagonals. The vacuum (dashed) does not fit within
the covariance ellipse. The squeezed state (red) does and is the pure Gaussian state that fits
with the smallest $I_G$, with $\delta_-=\frac14$ and $I_G=G(\delta_-)=0.22$, while
$I_G(\gamma)=1.76$.}
\label{fig:ellipses}
\end{figure}

From now on, $\gamma_0$ always denotes the covariance matrix of a pure Gaussian state, for which $\det\gamma_0=\frac14$, with
entries $\sigma_{x,0}^2$, $\sigma_{p,0}^2$ and $\sigma_{xp,0}$. We write $\gamma_0\le\gamma$ when $\gamma-\gamma_0$ is positive semidefinite.
Geometrically, it means that the covariance ellipse ${\mathcal E}_{\gamma_0} \equiv \{r:\,r^T\gamma_0^{-1}r\le1\}$ of $\gamma_0$, whose
semi-axes are the square roots of the eigenvalues of $\gamma_0$, lies inside the covariance ellipse ${\mathcal E}_\gamma$ of $\gamma$ (see Fig.~\ref{fig:ellipses}).  Below, we shall prove the following family of upper bounds on the correction term $B(\gamma)$ for a state with covariance matrix $\gamma$:
\begin{equation}
B(\gamma)\le I_G(\gamma_0)\quad\text{for every}\quad\gamma_0\le\gamma,
\label{eq:minIG}
\end{equation}
that is, for every pure Gaussian state whose covariance ellipse ${\mathcal E}_{\gamma_0}$ fits inside that of $\gamma$.

Before proving Eq.~\eqref{eq:minIG}, we recall two elementary facts about mixtures. First, for any mixture of probability densities, the entropy exceeds the average entropy of the components by at most the entropy
of the weights \cite{CoverThomas2006},
\begin{equation}
h\Big(\sum_iw_iP_i\Big)\le\sum_iw_ih(P_i)+H(\{w_i\}),
\label{eq:mixbound}
\end{equation}
where $H(\{w_i\})=-\sum_iw_i\ln w_i$ is the entropy of the random choice of the
component, and equality holds when the components do not overlap. Second, the covariance matrix of a mixture is the average covariance matrix
of its components plus the covariance matrix of their means.

Now, the proof of the upper bound~\eqref{eq:minIG} relies on the fact that $B$ does not increase when a covariance matrix is added to $\gamma$ via classical mixing. To show this, let $\rho$ be a state with covariance matrix $\gamma$, and let $\Gamma$ be any positive semidefinite matrix, with eigenvalues $\nu_k\ge0$ and orthonormal eigenvectors $e_k$ ($k=1,2$), so that $\Gamma=\sum_k \nu_k e_k e_k^T$. With a small probability, we apply a random displacement to $\rho$, given by the channel 
$\rho\to\sum_jp_j\hat D(r_j)\rho\hat D(r_j)\dg$, 
where $\hat D(r)=\exp[i(r_p\hat x-r_x\hat p)]$
displaces the state by the phase-space vector $r=(r_x,r_p)$ and the weights $p_j\ge0$, with $\sum_jp_j=1$, are the probabilities of the displacements $r_j$. We choose a scenario where the four displacements
$\pm r_k$ with $r_k=\sqrt{\nu_k/(2\lambda)}\,e_k$ are applied, each with a small weight~$\lambda$, while the state is unchanged with the remaining weight $1-4\lambda$. The displacements have zero mean and covariance $2\lambda\sum_k r_k r_k^T=\Gamma$, which is independent of $\lambda$, so that the resulting state has covariance $\gamma+\Gamma$. A displacement shifts the distributions of $x$ and $p$ without changing their entropies, so that, by the mixture bound \eqref{eq:mixbound}, the entropies of the resulting state $\rho'$ exceed those of $\rho$ by at most the entropy of the weights $H(\{\lambda,\lambda,\lambda,\lambda,1-4\lambda\})$. As $\lambda\to0$ the displacements become rare and large, $|r_k|\propto\lambda^{-1/2}$, and the entropy of the weights vanishes. Every value of $h(x)+h(p)$ that is reached with covariance $\gamma$ is thus approached arbitrarily closely with covariance $\gamma+\Gamma$. Since $B(\gamma)$ is the infimum~\eqref{eq:B} over all states with covariance $\gamma$, we have
\begin{equation}
B(\gamma+\Gamma)\le B(\gamma)\quad\text{for every}\quad\Gamma\ge0 .
\label{eq:Bmono}
\end{equation}

The proof of the upper bound~\eqref{eq:minIG} is concluded by applying Eq.~\eqref{eq:Bmono} to any pure Gaussian state with covariance matrix $\gamma_0$. Such a state satisfies $h(x)+h(p)=\lnpe + I_G(\gamma_0)$, and therefore $B(\gamma_0)\le I_G(\gamma_0)$. Combining this with Eq.~\eqref{eq:Bmono}, replacing $\gamma$ with $\gamma_0$ and taking
$\Gamma=\gamma-\gamma_0$, we obtain Eq.~\eqref{eq:minIG}.

Note that this construction based on displaced states is just a convenient choice, sufficient for our needs. Indeed, finding an upper bound on the infimum $B$ requires defining only one family of displaced states, so that any set of displacements with covariance $\Gamma$ and a vanishing entropy of the weights would serve this purpose. Actually, the use of displacements is not even necessary. Mixing $\rho$ with any other state of small weight, centered far from $\rho$ and with finite marginal entropies, also adds covariance at an entropic cost that vanishes as the weight goes to zero, as in the example of Appendix~\ref{app:low}. Our construction is, however, particularly suitable because randomly displaced states have a covariance matrix that is equal to $\gamma+\Gamma$ exactly for every $\lambda$.

\subsection{Tightest upper bound on $B(\gamma)$}
\label{sec:G}

We have found a family of upper bounds on $B(\gamma)$ that depend on the covariance matrix $\gamma_0$ of any pure Gaussian state whose covariance ellipse fits inside that of $\gamma$.  It remains to choose, among these pure Gaussian states, the one whose covariance matrix $\gamma_0$ gives the lowest, and hence tightest, upper bound. To do so, we first bring $\gamma$ to a simpler form by rescaling the quadratures $x\to ax$ and $p\to p/a$, with $a>0$. 
This rescaling takes $\sigma_x\to a\sigma_x$,
$\sigma_p\to\sigma_p/a$, and does not change $\sigma_{xp}$, so that 
it maps the covariance matrices of pure Gaussian states onto those of pure Gaussian states (it amounts to squeezing). Note that it preserves the ordering $\gamma_0\le\gamma$ and that $I_G$ remains unchanged. The upper bound~\eqref{eq:minIG} can therefore be evaluated in the rescaled quadratures $(ax,p/a)$ as well as the original ones $(x,p)$. We choose $a^2=\sigma_p/\sigma_x$ in order to make the two variances equal to $\sigma_x\sigma_p$. The rescaled quadratures are then called ``balanced'', and their covariance matrix is
\begin{equation}
\gamma_{\mathrm{bal}}=\begin{pmatrix}\sigma_x\sigma_p&\sigma_{xp}\\ \sigma_{xp}&\sigma_x\sigma_p\end{pmatrix}.
\label{eq:gammabal}
\end{equation}

A covariance matrix with equal diagonal entries such as \eqref{eq:gammabal} has its eigenvectors $(1,\pm1)/\sqrt2$ along the two diagonals in phase space, which are the principal axes of its covariance ellipse. The ``rotated'' quadratures are thus
\begin{equation}
\hat u_\pm=\frac1{\sqrt2}\Big(a\hat x\pm s\,\frac{\hat p}a\Big),\qquad[\hat u_-,\hat u_+]=is,
\label{eq:upm}
\end{equation}
where $s$ is the sign of $\sigma_{xp}$, and the eigenvalues of \eqref{eq:gammabal} are the variances of $\hat u_\pm$, namely
\begin{equation}
\delta_\pm=\sigma_x\sigma_p\pm|\sigma_{xp}| ,
\label{eq:deltapm}
\end{equation}
with $\delta_+\delta_-=\det\gamma\ge\tfrac14$.
The covariance matrix in the rotated quadratures $(u_-,u_+)$ is therefore diagonal 
\begin{equation}
\gamma_{u}=\mathrm{diag}(\delta_-,\delta_+).
\end{equation}
The covariance ellipse of $\gamma_{\mathrm{bal}}$ has its minor axis along $u_-$, with semi-axis $\sqrt{\delta_-}$, and its major
axis along $u_+$, with semi-axis $\sqrt{\delta_+}$. The covariance ellipses of some example states are represented in  Fig.~\ref{fig:ellipses} (the states are already balanced, with $u_-$ along the antidiagonal).

In order to express the upper bound $I_G(\gamma_0)$, we choose a pure Gaussian state of covariance matrix $\gamma_0$ with the same principal axes. In the rotated quadratures $(u_-,u_+)$, its covariance matrix is
\begin{equation}
\gamma_0=\mathrm{diag}\Big(\mu,\frac1{4\mu}\Big),
\label{eq:mu}
\end{equation}
where $\mu>0$ is still to be chosen. Since $\gamma$ and $\gamma_0$ are diagonal in the same variables, $\gamma-\gamma_0=\mathrm{diag}(\delta_--\mu,\delta_+-1/(4\mu))$.
The covariance ellipse of $\gamma_0$ thus fits inside
that of $\gamma$, i.e. $\gamma_0\le\gamma$, provided
\begin{equation}
\mu\le\delta_-\qquad\text{and}\qquad\frac1{4\mu}\le\delta_+ .
\label{eq:fit}
\end{equation}
The bound $I_G(\gamma_0)$ can be calculated in terms of the variances and
covariance of the balanced quadratures, so we change variables. From \eqref{eq:upm}, the balanced quadratures
are $(u_++u_-)/\sqrt2$ and $s(u_+-u_-)/\sqrt2$. Since $u_+$ and $u_-$ are uncorrelated in the state $\gamma_0$, we have
\begin{equation}
\sigma_{x,0}^2=\sigma_{p,0}^2=\frac12\Big(\frac1{4\mu}+\mu\Big),\qquad
\sigma_{xp,0}=\frac s2\Big(\frac1{4\mu}-\mu\Big).
\label{eq:gamma0xp}
\end{equation}
Since $\det\gamma_0=\frac14$, we obtain
\begin{equation}
I_G(\gamma_0)=\ln(2\sigma_{x,0}\sigma_{p,0})=\ln\Big(\mu+\frac1{4\mu}\Big).
\label{eq:I_G_function_of_mu}
\end{equation}
This function vanishes at $\mu=\frac12$, where $\gamma_0$ corresponds to the vacuum in the balanced variables, and is positive otherwise. If $\delta_-\ge\frac12$, the choice $\mu=\frac12$ satisfies \eqref{eq:fit}, since $\delta_+\ge\delta_-\ge\frac12$. The bound $I_G(\gamma_0)$ then vanishes, so that Eq.~\eqref{eq:minIG} gives $B(\gamma)\le0$, and hence
$B(\gamma)=0$ by the BBM relation.. Otherwise, if $\delta_- < \frac12$, the first condition in \eqref{eq:fit} excludes choosing $\mu=\frac12$. Since the function \eqref{eq:I_G_function_of_mu} decreases for increasing $\mu$ (in the range $\mu<\frac12$), the best choice for $\mu$ is its largest value allowed by the first condition in \eqref{eq:fit}, namely $\mu=\delta_-$, for
which the second condition yields $\delta_+\delta_-\ge\frac14$, which always holds. Overall, Eq.~\eqref{eq:minIG} with
$\mu=\min(\delta_-,\frac12)$ then gives
\begin{equation}
B(\gamma)\le G(\delta_-),
\label{eq:Bbound}
\end{equation}
where 
%the lower bound is the BBM relation and
\begin{equation}
G(\delta_-)=\begin{cases}\ln\Big(\delta_-+\dfrac1{4\delta_-}\Big), & \delta_-<\frac12,\\[2mm]
0, & \delta_-\ge\frac12 .\end{cases}
\label{eq:G}
\end{equation}
For $\delta_-\ge\frac12$, $\gamma_0$ is the covariance matrix of the
vacuum in the balanced variables [Fig.~\ref{fig:ellipses}(a)] and $B(\gamma)=0$. All of the correlations in $\gamma$ can then be attributed to random displacements of a pure Gaussian state that has no intrinsic correlation between $x$ and $p$. In the balanced variables $\gamma_{\mathrm{bal}}=\frac12I+\Gamma$ with $\Gamma\ge0$, so that the state has the covariance matrix of the vacuum with classical Gaussian noise added. For $\delta_-<\frac12$, $\gamma_0$ is squeezed below the vacuum level along $u_-$, with $\mathrm{Var}(u_-)=\delta_-$ [Fig.~\ref{fig:ellipses}(b)], and its correlations between $x$ and $p$ give
$G(\delta_-)>0$. Random displacements cannot reduce the variance of any quadrature, so that this squeezing cannot be attributed to them and must be present in the pure Gaussian state of covariance matrix $\gamma_0$.

The value $G(\delta_-)\ge 0$ is the smallest bound \eqref{eq:minIG} given by any pure
Gaussian state, whatever its principal axes,
\begin{equation}
G(\delta_-)=\min_{\gamma_0\le\gamma}I_G(\gamma_0).
\label{eq:Gmin}
\end{equation}
For $\delta_-\ge\frac12$ this follows from $I_G\ge0$. To see this for $\delta_-<\frac12$, let $\gamma_0$ be any pure Gaussian state whose covariance ellipse fits inside that of $\gamma$, and let $\sigma_\pm^2$ be its variances along $u_\pm$. The
condition $\gamma_0\le\gamma$ means that no quadrature has a larger variance in $\gamma_0$
than in $\gamma$, which for $\hat u_-$ reads $\sigma_-^2\le\delta_-$. Since $\hat u_\pm$
are conjugate variables, $\sigma_+^2\ge1/(4\sigma_-^2)\ge1/(4\delta_-)$. The covariance of
the balanced $x$ and $p$ is then
\begin{equation}
|\sigma_{xp,0}|=\frac12\big|\sigma_+^2-\sigma_-^2\big|\ge\frac12\Big(\frac1{4\delta_-}-\delta_-\Big)>0 .
\end{equation}
For a pure state $\sigma_{x,0}^2\sigma_{p,0}^2=\frac14+\sigma_{xp,0}^2$, so that
$I_G(\gamma_0)=\frac12\ln(1+4\sigma_{xp,0}^2)\ge\ln[\delta_-+1/(4\delta_-)]=G(\delta_-)$,
with equality for the state \eqref{eq:mu} with $\mu=\delta_-$, which has the same principal axes as $\gamma$.

The upper bound \eqref{eq:Bbound} uses only two properties of $B$: it does
not increase when covariance is added, Eq.~\eqref{eq:Bmono}, and it does not exceed $I_G$ for pure Gaussian states. Any function $C(\gamma)$ with these two properties obeys the same argument, $C(\gamma)\le C(\gamma_0)\le I_G(\gamma_0)$ for every $\gamma_0\le\gamma$, and therefore $C(\gamma)\le G(\delta_-)$ by Eq.~\eqref{eq:Gmin}. The function $G(\delta_-)$ has both properties itself, and, in fact, it is the largest function with these two properties. Indeed, $\delta_-$ does not decrease when covariance is added (since it is a minimum quadrature variance), so that $G(\delta_-)$ does not increase. For a pure Gaussian state $\delta_+\delta_-=\frac14$, so
that $\delta_-\le\frac12$ and $G(\delta_-)=\ln(\delta_-+\delta_+)=\ln(2\sigma_x\sigma_p)=I_G(\gamma)$. Thus, no correction term that depends only on the covariance matrix can raise the lower bound of~\eqref{eq:bbm} by more than $G(\delta_-)$. In other words, we have shown that any admissible correction term $C(\gamma)$ cannot exceed $G(\delta_-)$.

\subsection{Consequence for relation (3)}
\label{sec:hjc}
As it appears, the upper bound $G(\delta_-)$ contradicts the validity of relation \eqref{eq:hjc} for all states. At fixed $\delta_-$, the term $I_G(\gamma)$ of relation \eqref{eq:hjc} is an
increasing function of $\delta_+$. Indeed, in the balanced variables,
$I_G=\ln(\sigma_x\sigma_p/\sqrt{\det\gamma})=\ln\left((\delta_++\delta_-)/(2\sqrt{\delta_+\delta_-})\right)$,
which increases with $\delta_+$ since $\delta_+>\delta_-$. Thus, to find the smallest possible $I_G$, we need to choose the smallest possible $\delta_+$. 
For $\delta_-<\frac12$, the smallest allowed value is $\delta_+=1/(4\delta_-)$, which corresponds to pure Gaussian states, in which case $I_G=G(\delta_-)$.
For $\delta_-\ge\frac12$, the smallest allowed value is $\delta_+=\delta_-$, that is $\sigma_{xp}=0$, where
$I_G=0=G(\delta_-)$. Hence $I_G(\gamma)\ge G(\delta_-)$ for every state, with equality only when $\gamma$ is the covariance matrix of a pure Gaussian state or when there is no correlation, $\sigma_{xp}=0$. Otherwise, $B(\gamma)\le G(\delta_-)<I_G(\gamma)$ and there must exist states with covariance matrix $\gamma$ that violate~\eqref{eq:hjc}.

In Appendix~\ref{app:counter}, we give
several explicit counterexamples. In general, these are mixtures or superpositions of two states that are relatively displaced along the diagonal in phase space. 
An equal mixture $\rho_t$ of two coherent states centered at
$\pm(t,t)$ violates \eqref{eq:hjc} at least for $t^2>15.25$, and the violation grows like $\ln t$ (see Appendix~\ref{app:mixed}). The corresponding even cat state $\ket{\psi_t}$ is
pure and violates it from essentially the same mean photon number (see Appendix~\ref{app:cat}). Finally, the superposition of the vacuum
with a small amplitude of a distant coherent state violates \eqref{eq:hjc} at every value of
$\expval{\hat a\dg\hat a}-|\expval{\hat a}|^2>0$, by pure states arbitrarily close to the
vacuum in norm (see Appendix~\ref{app:low}).

\subsection{Lower bound on $B(\gamma)$}
\label{sec:lower}
In Sec.~\ref{sec:G}, we have shown that $B(\gamma)\le G(\delta_-)$. This does not mean, however, that this upper bound is necessarily reachable, or, in other words, that adding the correction term $G(\delta_-)$ in~\eqref{eq:bbm} yields a valid uncertainty relation for all states. In order to argue that $B(\gamma)$ cannot be  ``far from'' its upper bound, we now derive a $\gamma$-dependent lower bound on $B(\gamma)$. For the rotated
quadrature $\hat X_\theta=\hat x\cos\theta+\hat p\sin\theta$, we have
$[\hat x,\hat X_\theta]=i\sin\theta$, and the BBM relation for this pair reads $h(x)+h(X_\theta)\ge\ln(\pi e|\sin\theta|)$ \cite{Guanlei2009}. Since the Gaussian distribution has the largest entropy at fixed variance, we have $h(X_\theta)\le\frac12\ln[2\pi e\,\mathrm{Var}(X_\theta)]$.
Combining the two inequalities and maximizing $\sin^2\theta/\mathrm{Var}(X_\theta)$ over $\theta$, which gives
$\sigma_x^2/\det\gamma$, we obtain
\begin{equation}
h(x)\ge\frac12\ln\left(\frac{\pi e\,\sigma_x^2}{2\det\gamma}\right).
\label{eq:onequad}
\end{equation}
This is valid for every state, with equality for all pure Gaussian states. The same steps lead to a similar inequality for the $p$ quadrature. Adding the two inequalities and remembering $\delta_++\delta_- = 2 \sigma_x\sigma_p$ and $\delta_+ \delta_- = \det\gamma$ gives
\begin{equation}
B(\gamma)\ge P(\gamma)=\ln\left(\frac{\sigma_x\sigma_p}{2\det\gamma}\right)
=\ln\Big(\frac1{4\delta_+}+\frac1{4\delta_-}\Big),
\label{eq:Plower}
\end{equation}
to be compared with Eq.~\eqref{eq:G} for $G(\delta_-)$. For $\delta_-<\frac12$, the inequality $\delta_-\ge 1/(4\delta_+)$ gives
$P\le G$, with equality only for $\det\gamma=\frac14$, where $P=G=I_G$. For $\delta_-\ge\frac12$, the inequality
$\delta_+\ge\delta_-$ gives $P\le\ln(1/2\delta_-)\le0$. This is a useless lower bound since we know that $B\ge0$ as a consequence of the BBM relation. Thus, we have proven that $B(\gamma)$ belongs to the following interval,
\begin{equation}
L(\gamma)\le B(\gamma)\le G(\delta_-),
\end{equation}
where the lower bound is defined as $L(\gamma)=\max[0,P(\gamma)]$.
Of course, $L(\gamma)$ itself is an admissible correction term, as every state satisfies
\begin{equation}
h(x)+h(p)\ge\lnpe+L(\gamma).
\label{eq:Lrelation}
\end{equation}
Interestingly, we note that inequality \eqref{eq:Lrelation} can be viewed as relation \eqref{eq:hjc} with a reduced correction term. Since
$I_G(\gamma)=\ln(\sigma_x\sigma_p/\sqrt{\det\gamma})$, Eq.~\eqref{eq:Plower} reads
$P(\gamma)=I_G(\gamma)-S_2(\rho_G)$, where
$S_2(\rho_G)=-\ln\mathrm{Tr}\,\rho_G^2=\frac12\ln(4\det\gamma)$ is the R\'enyi 2-entropy of the
Gaussian state $\rho_G$ with covariance matrix $\gamma$. Relation \eqref{eq:hjc} thus holds once
$S_2(\rho_G)$ is subtracted from $I_G$.

We conclude this section by showing that the gap $g(\gamma)=G(\delta_-)-L(\gamma)$ 
can be bounded by considering two constraints, each for a different region of $\delta_-$.
Since $L\ge P$, $g\le G-P\le\ln(1+4\delta_-^2)$, which increases with $\delta_-$. Since $L\ge0$,
$g\le G(\delta_-)$, which decreases with $\delta_-$. The two bounds are equal to $\ln\frac54$ at
$\delta_-=\frac14$ [Fig.~\ref{fig:numerics}(a)]. Hence, for every covariance matrix $\gamma$, the gap satisfies
\begin{equation}
0\le g(\gamma)\le\ln\tfrac54 .
\label{eq:lnfivequarters}
\end{equation}
Our conjectured relation \eqref{eq:propose} is therefore proven wherever $g=0$, whereas a violation elsewhere would have to be smaller than $\ln\tfrac54$. We have $g=0$ for pure Gaussian states, in which case $L=B=G=I_G$ and the earlier relation~\eqref{eq:hjc} holds, or whenever $\delta_-\ge\frac12$, in which case $L=B=G=0$ and the BBM relation is optimal. We note that the bound \eqref{eq:lnfivequarters} cannot be improved: it is indeed approached for a mixture of two squeezed
states whose relative displacement $2t\rightarrow \infty$, as shown in Appendix~\ref{app:mixed}. This state is a mixture of pure Gaussian states and therefore
satisfies relation \eqref{eq:propose} (Sec.~\ref{sec:concavity}). The largest gap thus
reflects a limitation of the lower bound $L(\gamma)$, not of the upper bound $G(\delta_-)$.

\section{Entropic counterpart to the Schr\"odinger--Robertson relation}
\label{sec:conjecture}
We conjecture that the upper bound in \eqref{eq:Bbound} is tight, $B(\gamma)=G(\delta_-)$, that is, that every state satisfies
\begin{equation}
h(x)+h(p)\;\ge\;\lnpe+G(\delta_-),
\label{eq:conj}
\end{equation}
with $\delta_-=\sigma_x\sigma_p-|\sigma_{xp}|$. For $\delta_-\ge\frac12$, $G=0$ and relation~\eqref{eq:conj} is the BBM relation. In terms of entropy powers, relation
\eqref{eq:conj} reads 
\begin{equation}
N_xN_p\ge\sigma_{x,0}^2\sigma_{p,0}^2,
\label{eq:conjN}
\end{equation}
where $\sigma_{x,0}$ and $\sigma_{p,0}$ are the standard deviations of the balanced quadratures in the pure Gaussian
state \eqref{eq:mu} with $\mu=\min(\delta_-,\frac12)$, since
$2\sigma_{x,0}\sigma_{p,0}=\mu+1/(4\mu)=e^{G(\delta_-)}$. By Eq.~\eqref{eq:Gmin}, this is the
pure Gaussian state with the smallest uncertainty product $\sigma_{x,0}\sigma_{p,0}$ among
those with $\gamma_0\le\gamma$, that is, whose covariance ellipse fits inside that of the
state.  For $\delta_-\ge\frac12$ it is
the vacuum in the balanced variables. Both sides of \eqref{eq:conjN} are invariant under the rescaling
$x\to ax$, $p\to p/a$. In this section we derive its
properties, all of which hold without further assumptions.

%\subsection{Saturation and the Schr\"odinger--Robertson relation}
\subsection{Minimum-uncertainty states}
\label{sec:properties}

Relation \eqref{eq:conj} is saturated by all pure Gaussian
states, since $G(\delta_-)=I_G(\gamma)$ for these states, as shown at the end of
Sec.~\ref{sec:G}. It also implies the Schr\"odinger--Robertson relation
$\det\gamma\ge\frac14$. States with $\delta_-\ge\frac12$ satisfy it automatically, since
$\det\gamma=\delta_+\delta_-\ge\delta_-^2\ge\frac14$, so that only states with
$\delta_-<\frac12$ need to be considered. For these, inserting
$h(x)+h(p)\le\ln(2\pi e\,\sigma_x\sigma_p)$ into \eqref{eq:conj} and using
$2\sigma_x\sigma_p=\delta_++\delta_-$ gives $\delta_++\delta_-\ge\delta_-+1/(4\delta_-)$,
that is, $\det\gamma=\delta_+\delta_-\ge\frac14$. Relation \eqref{eq:conj} thus implies the Schr\"odinger--Robertson relation just like the BBM relation implies the Heisenberg relation: indeed,
replacing entropy powers with variances, which can only be larger, turns \eqref{eq:conjN} into
$\sigma_x\sigma_p\ge\sigma_{x,0}\sigma_{p,0}$, which is equivalent to
$\det\gamma\ge\frac14$.

Note that relations \eqref{eq:hjc} and \eqref{eq:Lrelation} also imply the Schr\"odinger--Robertson relation for the same reason.  Each of the three correction terms ($I_G$, $L$, and $G$) is equal to $\ln(2\sigma_x\sigma_p)$ when $\det\gamma=\frac14$ and exceeds it when $\det\gamma<\frac14$. Since $h(x)+h(p)\le\lnpe+\ln(2\sigma_x\sigma_p)$ for every state, each relation therefore implies $\det\gamma \geq \frac14$.
What singles out relation \eqref{eq:conj}, compared to relations \eqref{eq:hjc} and \eqref{eq:Lrelation}, is that $G(\delta_-)$ is the largest correction term that a relation of this form can have (Sec.~\ref{sec:G}).
    
\subsection{The parameter $\delta_-$}
\label{sec:delta}

The parameter $\delta_-$ can be written without any reference to the balanced variables. For
any other $a$, the variance of $(a\hat x-s\hat p/a)/\sqrt2$ is
$\frac12(a^2\sigma_x^2+\sigma_p^2/a^2)-|\sigma_{xp}|\ge\delta_-$, so that $\delta_-$ is the
smallest variance of any quadrature of the form $(a\hat x\pm\hat p/a)/\sqrt2$,
\begin{equation}
\delta_-=\min_{a>0,\;s=\pm1}\mathrm{Var}\Big(\frac{a\hat x+s\hat p/a}{\sqrt2}\Big).
\label{eq:deltamin}
\end{equation}
Up to
normalization, these are all of the quadratures other than $\hat x$ and $\hat p$, since a
rotated quadrature $\hat X_\theta=\hat x\cos\theta+\hat p\sin\theta$ is equal to
$\sqrt{|\sin2\theta|}\,(a\hat x\pm\hat p/a)/\sqrt2$ with $a^2=|\cot\theta|$ and the sign of
$\tan\theta$. Thus,
\begin{equation}
\delta_-=\min_\theta\frac{\mathrm{Var}(X_\theta)}{|\sin2\theta|},
\label{eq:deltatheta}
\end{equation}
and the condition $\delta_-<\frac12$ means that some rotated quadrature has
$\mathrm{Var}(X_\theta)<\frac12|\sin2\theta|$. A positive $G$ therefore requires
squeezing below the vacuum level along a quadrature other than $\hat x$ and $\hat p$, which
is the only way a pure Gaussian state can have a correlation between $x$ and $p$.
Since $G$ is nonincreasing, Eq.~\eqref{eq:deltatheta} gives, for every $\theta$ with
$\sin2\theta\neq0$,
\begin{equation}
h(x)+h(p)\ge\lnpe+G\Big(\frac{\mathrm{Var}(X_\theta)}{|\sin2\theta|}\Big),
\label{eq:anytheta}
\end{equation}
so that relation \eqref{eq:conj} bounds the entropies of $x$ and $p$ through the variance of
any single other quadrature, and the strongest of these bounds (over $\theta$) is
\eqref{eq:conj} itself.

\subsection{Concavity and mixtures of Gaussian states}
\label{sec:concavity}

The uncertainty functional that is associated with relation~\eqref{eq:conj},
\begin{equation}
F_G(\rho):=h(x)+h(p)-G(\delta_-),
\label{eq:FG}
\end{equation}
is concave in the state. To show this, let $\rho=\sum_iw_i\rho_i$, where $h_i$, $\gamma_i$, and
$\delta_{-,i}$ refer to $\rho_i$. By the law of total covariance,
$\gamma=\sum_iw_i\gamma_i+\Gamma_m$, where the covariance matrix $\Gamma_m$ of the means of
the components is positive semidefinite, so that $\gamma\ge\sum_iw_i\gamma_i$. By
Eq.~\eqref{eq:deltamin}, $\delta_-$ is the minimum over $a$ and $s$ of the variance
$\frac12(a^2\sigma_x^2+\sigma_p^2/a^2)+s\sigma_{xp}$. Each of these variances is a
linear and nondecreasing function of $\gamma$ in the order of positive semidefinite
matrices, since it equals $\frac12v^T\gamma v$ with $v=(a,s/a)$, and a minimum of such functions is concave and
nondecreasing in $\gamma$, so that
\begin{equation}
\delta_-(\gamma)\ge\delta_-\Big(\sum_iw_i\gamma_i\Big)\ge\sum_iw_i\delta_{-,i}.
\end{equation}
Thus, $\delta_-$ is not reduced by the
random displacement described by the covariance matrix $\Gamma_m$ of the means of the
components, and for the average $\sum_iw_i\gamma_i$ the smallest of the averaged variances is
at least the average of the smallest variances of the components.
Evaluating the first and second derivatives of $G$ for $\delta_-<\frac12$ shows that $G$
is convex and nonincreasing, with $G'(\frac12)=0$. It
follows that
\begin{equation}
G(\delta_-)\le G\Big(\sum_iw_i\delta_{-,i}\Big)\le\sum_iw_iG(\delta_{-,i}).
\label{eq:Gconvex}
\end{equation}
By concavity of the differential entropy, $h(x)+h(p)\ge\sum_iw_i[h_i(x)+h_i(p)]$.
Subtracting \eqref{eq:Gconvex} from this inequality, we obtain
\begin{equation}
F_G\Big(\sum_iw_i\rho_i\Big)\ge\sum_iw_iF_G(\rho_i).
\end{equation}
In particular, if the states $\rho_i$ satisfy relation \eqref{eq:conj}, so does any mixture of them.

Since pure Gaussian states saturate \eqref{eq:conj}, it holds for every mixture of pure Gaussian states, with arbitrary displacements and squeezing, and hence for every state with a nonnegative Glauber--Sudarshan $P$ function. The states used to obtain
\eqref{eq:Bbound} are themselves mixtures of pure Gaussian states, so that the infimum over the convex hull of Gaussian states is exactly $G(\delta_-)$.  Relation \eqref{eq:conj} is thus established on the convex hull of Gaussian states, where relation \eqref{eq:hjc} fails (Sec.~\ref{sec:hjc}), and since every mixed state is a mixture of pure states, it remains to prove it for pure non-Gaussian states.

\subsection{Non-Gaussianity of the marginals}
\label{sec:negentropy}

Relation \eqref{eq:conj} can also be read as a bound on the non-Gaussianity of the marginal
distributions. Since the Gaussian distribution has the largest entropy at a given variance
\cite{CoverThomas2006}, the entropy of the position marginal can be written as
\begin{equation}
h(x)=\tfrac12\ln(2\pi e\,\sigma_x^2)-J(x),
\label{eq:negentropy}
\end{equation}
and similarly for $p$. Here $J(x)\ge0$ is the relative entropy of $P(x)$ with respect to the Gaussian distribution
with the same mean and variance, also called the negentropy, which vanishes only when $P(x)$
is Gaussian \cite{Son2015,FHH2021}. In these terms the BBM relation
reads $J(x)+J(p)\le\ln(2\sigma_x\sigma_p)$ \cite{Son2015,FHH2021}, so that the
non-Gaussianity of the marginals is bounded by the amount by which the state exceeds the
Heisenberg bound. Relation \eqref{eq:conj} reads
\begin{equation}
J(x)+J(p)\le\ln(2\sigma_x\sigma_p)-G(\delta_-)
=\ln\frac{\sigma_x\sigma_p}{\sigma_{x,0}\sigma_{p,0}} ,
\label{eq:conjJ}
\end{equation}
with $\sigma_{x,0}\sigma_{p,0}$ as in Eq.~\eqref{eq:conjN}, for every state. The
non-Gaussianity that the marginals can carry is thus bounded by the logarithm of the ratio
of the uncertainty products of $\gamma$ and $\gamma_0$, and
vanishes when $\gamma$ is the covariance matrix of a pure Gaussian state.

\section{Numerical tests}
\label{sec:numerics}
\begin{figure}[t]
\centering
\includegraphics[width=\columnwidth]{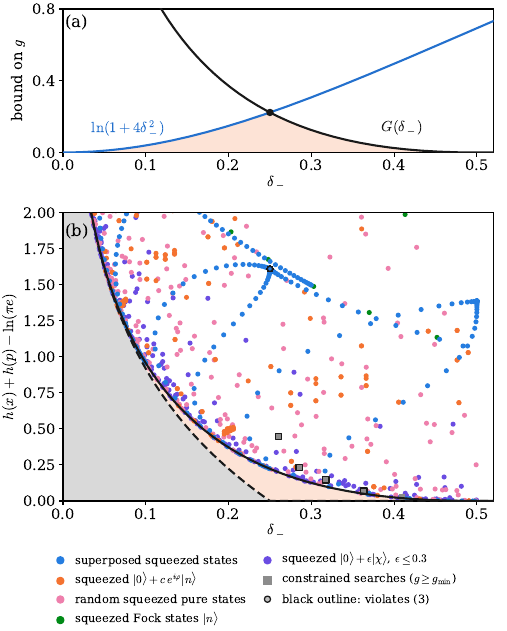}
\caption{(a) Upper bounds on the gap $g=G(\delta_-)-L(\gamma)$ between the conjectured and the proven
correction terms (Sec.~\ref{sec:lower}): $\ln(1+4\delta_-^2)$, from $L\ge P$, and $G(\delta_-)$,
from $L\ge0$. They cross at $\delta_-=\frac14$ (dot), where both equal $\ln\frac54$, and $g$ lies
in the shaded region. (b) Entropy excess $h(x)+h(p)-\lnpe$ against $\delta_-$ for the tested
states.  Relation \eqref{eq:conj} holds on and above the solid curve $G(\delta_-)$, and since
$P>\ln(1/4\delta_-)$ by Eq.~\eqref{eq:Plower}, relation
\eqref{eq:Lrelation} implies that no state lies below the dashed curve $\max[0,\ln(1/4\delta_-)]$
(gray region). A violation of relation \eqref{eq:conj} would have to lie in the shaded band
between the two curves, whose height is that of the shaded region in (a). Shown are 482
superpositions of two squeezed states, 498 squeezed superpositions $\ket0+ce^{i\varphi}\ket n$,
118 squeezed Fock states, 489 random squeezed states and 393 random states close to the squeezed
vacuum, all with $\delta_-<\frac12$, and the end points of the five constrained searches
(squares). Of these, 1039 have an entropy excess above 2 and lie outside the plotted range. Points
with a black outline violate relation \eqref{eq:hjc}.}
\label{fig:numerics}
\end{figure}

By Sec.~\ref{sec:concavity}, relation \eqref{eq:conj} holds for every mixture of Gaussian states,
and by Sec.~\ref{sec:lower} it holds wherever $g=0$. A violation therefore requires a pure
non-Gaussian state with $\delta_-<\frac12$, and it would be smaller than $g$. We thus tested pure
states with $\delta_-<\frac12$, and we report the margin
$m=h(x)+h(p)-\lnpe-G(\delta_-)$, which is proven to satisfy $m\ge-g$ and is conjectured to be
nonnegative. The tests are informative in proportion to $g$, which is small near the pure
Gaussian states and for strong squeezing, and largest close to $\ln\frac54$, near
$\delta_-=\frac14$ with large $\det\gamma$ [Fig.~\ref{fig:numerics}(a)].

We write a pure state as a Gaussian unitary applied to a superposition of Fock states
$\ket\phi$. Every Gaussian unitary is a displacement combined with a phase-space rotation, a
squeezing along a fixed axis, and a second rotation \cite{Braunstein2005}. Relation
\eqref{eq:conj} is unchanged by displacements, by the rescaling $x\to ax$, $p\to p/a$, and by
complex conjugation of the wave function, and a phase-space rotation applied before the squeezing
only changes the phases of the Fock amplitudes of $\ket\phi$. It is therefore sufficient to test
the states $\hat S_r\ket\phi$, where the squeezing operator $\hat S_r$ reduces the variance of the
antidiagonal quadrature $(\hat x-\hat p)/\sqrt2$ to $e^{-2r}/2$. Writing the squeezing explicitly
lets a few Fock states describe strongly squeezed non-Gaussian states. The numerical methods are
described in Appendix~\ref{app:methods}.

We tested four families of states. Family (i)  are superpositions of two squeezed states,
$\ket{\psi_I}\propto\hat D(\beta)\hat S_r\ket0+e^{i\varphi}\hat D(-\beta)\hat S_r\ket0$ with
$\beta=t(1+i)/\sqrt2$, which are the pure counterparts of the mixtures of
Fig.~\ref{fig:ellipses}(b) and include the cat state of Appendix~\ref{app:cat}. Family (ii) are squeezed
superpositions $\hat S_r(\ket0+ce^{i\varphi}\ket n)$ of the vacuum and one Fock state, with
$n\le6$. Family (iii) are squeezed Fock states $\hat S_r\ket n$, with $n\le8$, and family (iv) was composed of $1000$ states
$\hat S_r\ket\phi$ with random $\ket\phi$ in the span of the first eleven Fock states, $400$ of
them close to the squeezed vacuum. The squeezing reaches $\delta_-\approx0.01$. Relation
\eqref{eq:conj} holds for every tested state, and the margin vanishes only as the state
approaches a pure squeezed state. Relation \eqref{eq:hjc} is violated in family (i), for
squeezed-quadrature variances $e^{-2r}/2\ge0.15$.

Since $m=0$ for every pure Gaussian state, a violation would most likely appear close to these
states. We therefore added to squeezed vacua, with $0.01\lesssim\delta_-\le\frac12$, small
admixtures of the Fock states $\ket1,\dots,\ket{16}$. To second order in the admixture, the
change of $m$ is a quadratic form in its 32 real amplitudes, so that a single calculation covers
all admixtures. Apart from admixtures that only displace or squeeze the state, which keep it
Gaussian, every such perturbation increases $m$. Pure Gaussian states are therefore local minima
of $m$, and no violation of \eqref{eq:conj} occurs in their neighborhood.

Finally, we searched for a violation by minimizing $m$ over the states of family (iv), using a
quasi-Newton (L-BFGS-B) algorithm. From 80 random starting points, every run ended at a pure
Gaussian state, with $2\sqrt{\det\gamma}-1<4\times10^{-7}$ and $m<6\times10^{-7}$, while the same
search applied to relation \eqref{eq:hjc} found violations in 31 of the 80 runs. Since $g=0$ at
these end points, we repeated the minimization with the constraint $g\ge g_{\min}$. For
$g_{\min}=0.02$, $0.05$, $0.1$, $0.15$ and $0.2$, the smallest margin found is $0.39$, $0.38$,
$0.46$, $0.55$ and $1.25$ times $g$, and among the states of the four families with $g>0.02$,
$m\ge1.3\,g$.  Within the four families, the states that come closest to the boundary are small perturbations of squeezed vacua:
$m<10^{-2}$ only for states with $2\sqrt{\det\gamma}-1<0.02$, for which $g<10^{-2}$ as well.

We have also evaluated relations \eqref{eq:hjc} and \eqref{eq:conj} numerically for all of the
single-mode counterexamples given explicitly in Refs.~\cite{He2026,VHCC2026,LiuQiao2026}.
Since the Wigner entropy is invariant under Gaussian unitary transformations while the marginal
entropies are not, we tested each state together with all of its Gaussian unitary
transformations. Every one of them satisfies both relations. The smallest margin lies between
$3\times10^{-7}$ and $4\times10^{-4}$, depending on the state, comparable to its Wigner entropy
deficit, and it is reached in the limit of infinite squeezing.

Figure~\ref{fig:numerics}(b) shows the entropy excess of the tested states against $\delta_-$.
No state lies below $G(\delta_-)$, that is, in the band where a violation would have to lie.

\section{Conclusion}
\label{sec:conclusion}
We have investigated covariance-dependent corrections to the Bia\l ynicki-Birula and Mycielski uncertainty relation that make it saturated by all pure Gaussian states, thereby extending the analogy with the Schrödinger-Robertson uncertainty relation. We have shown that no admissible correction term that depends only on the covariance matrix can raise the uncertainty bound by more than $G(\delta_-)$, where $\delta_-$ is the minimum variance along the principal axes of the covariance ellipse after rescaling the $x$ and $p$ quadratures to have equal variances. The quantity $G(\delta_-)$ is strictly positive only when some quadrature of the form $(a\hat x\pm\hat p/a)/\sqrt2$ is squeezed below the vacuum level. We have also proven that the largest admissible correction term is lower bounded by $L(\gamma)$, which reaches the upper bound $G(\delta_-)$ for pure Gaussian states [in which case they both coincide with $I_G(\gamma)$]. For these states, the optimal covariance-dependent entropic uncertainty relation is thus the earlier conjectured relation \eqref{eq:hjc}. Otherwise, $L(\gamma)$ falls short of $G(\delta_-)$ by less than $\ln(5/4)$, so that the largest admissible correction term is confined to a narrow band below $G(\delta_-)$. 

%If relation~\eqref{eq:conj} holds, the variance of any such quadrature already raises the lower bound of the BBM relation.
%$L(\gamma)=\max\{0,\ln[\sigma_x\sigma_p/(2\det\gamma)]\}$

We then conjectured that the upper bound $G(\delta_-)$ is, itself,
admissible, which leads to our main result, namely relation \eqref{eq:conj}. If true, this states that the only penalty that depends on $\gamma$ is the correlation between $x$ and $p$ that cannot be attributed to random displacements of a pure Gaussian state. Notably, relation \eqref{eq:conj} depends on the state under consideration only through its marginal ($x$ and $p$ quadrature) entropies and its covariance matrix, it is saturated by all pure Gaussian states, and it implies the Schr\"odinger--Robertson relation in the same way as the BBM relation implies the Heisenberg relation. Its associated uncertainty functional is concave, so that it provably holds for every mixture of Gaussian states. 

A noteworthy consequence of the present work is that the correction term $I_G(\gamma)$ in the earlier relation~\eqref{eq:hjc} must be replaced by $G(\delta_-)$. We show indeed, in Appendix~\ref{app:counter}, a specific procedure to build counterexamples to relation~\eqref{eq:hjc}.
Note that, as such, this modification to relation~\eqref{eq:hjc} does not invalidate the related statement known as the Wigner entropy conjecture~\cite{VHC2021}, namely the statement that the entropy of any nonnegative Wigner function is at least $\lnpe$. The latter conjecture had been proven for several classes of states, e.g., \cite{HJC2017,QianGagatsos2024,VHC2025}, but was recently disproved
\cite{He2026,VHCC2026,LiuQiao2026}.  The mixed-state counterexamples of Appendix~\ref{app:counter} are mixtures of pure Gaussian states, so that, by concavity of the entropy, their Wigner entropy is at least $\lnpe$. They therefore satisfy the Wigner entropy conjecture, whereas they violate relation~\eqref{eq:hjc}. Conversely, the known counterexamples to the Wigner entropy conjecture do not imply a violation of relation~\eqref{eq:hjc}. These observations do not exclude the existence of a Wigner-positive state that violates both relations.

Future work should be devoted to extending the proof of relation~\eqref{eq:conj} to all states: the remaining open part of the conjecture is thus a statement about pure non-Gaussian states
with covariance matrices such that $L(\gamma)<G(\delta_-)$. The numerical tests of Sec.~\ref{sec:numerics}, together with the local analysis around the pure Gaussian states, support it, but a definitive proof is still missing. If it is established, relation \eqref{eq:conj} would allow the applications of \eqref{eq:bbm} listed in the introduction to take the correlation between $x$ and $p$ into account. Furthermore, extensions of relation \eqref{eq:conj} to more general scenarios are possible. For one mode and two quadratures $\hat y$ and $\hat z$ with $[\hat y,\hat z]=iK\neq0$, a Gaussian unitary maps $\hat y$ and $\hat z/K$ to $\hat x$ and $\hat p$, and relation~\eqref{eq:conj} becomes $h(y)+h(z)\ge\ln(\pi e|K|)+G(\delta_-/|K|)$, with
$\delta_-=\sigma_y\sigma_z-|\sigma_{yz}|$. For $n$ modes, the mixing argument of Sec.~\ref{sec:upper} remains valid: it bounds any quantity that depends only on the covariance matrix by the smallest Gaussian mutual information between the positions and the momenta,
$\frac12\ln(\det A_0\det B_0/\det\gamma_0)$, over the pure Gaussian states with covariance matrix $\gamma_0\le\gamma$, where $A_0$ and $B_0$ are the position and momentum blocks of $\gamma_0$. We do not have a closed form for this bound in general, and leave it as a subject for future work. The $n$-mode relation of Ref.~\cite{HJC2017} and the relation for two vectors of quadratures of
Refs.~\cite{HertzThesis,HertzCerf2019} contain relation \eqref{eq:hjc} as a special case, for instance for the product of a one-mode state with the vacuum, hence the same replacement of $I_G$ by a smaller term applies to them.

This line of research on improving the BBM relation is part of a broader program aimed at finding an entropic uncertainty relation that admits all pure Gaussian states as minimum-uncertainty states and, more generally, that is invariant under symplectic transformations (Gaussian unitaries). Although relation \eqref{eq:conj} satisfies the first requirement, it is not invariant under symplectic transformations.  In fact, it must be stressed that no admissible correction term $C(\gamma)$ in the BBM relation can exhibit symplectic invariance and still raise the bound.  Indeed, for a single mode, such a term may only depend on the symplectic invariant $\det\gamma$. Then, for every value of $\det\gamma\ge\frac14$, the covariance matrix $\sqrt{\det\gamma}\,I$ has $\delta_-\ge\frac12$, so that $C\le B\le G(\delta_-)=0$ by Eq.~\eqref{eq:Bbound}. Note that, in contrast, a symplectic-invariant measure of uncertainty can be built from an observable acting on several copies of the state \cite{HOC2019}. This other approach is worth further investigation.

\bigskip
\emph{Note added.} During a literature search carried out while preparing the present manuscript, we found an online GitHub record \cite{OmegaIssue2026}, dated 4 November 2026, that also reports the mixed-state counterexample $\rho_t$ of Appendix~\ref{app:mixed}. Furthermore, after this manuscript had been completed, a paper by P.~Lian~\cite{Lian2026} appeared on the Hexagon repository, dated 10 December 2026, announcing the proof of sharp lower bounds on weighted sums of quadrature entropies. If confirmed, this result might enable us to carry out a full proof of our conjectured entropic uncertainty relation~\eqref{eq:conj}.

\section*{AI Use Disclosure}
A generative AI tool (Claude, Anthropic) was used to assist in the derivations, numerical
tests, and revision of the manuscript. All results contributed by AI were verified,
improved and curated by the authors, who take full responsibility for the content of the manuscript.

\begin{acknowledgments}
S.P.W. was supported by Fondo Nacional de Desarrollo Cient\'{\i}fico y Tecnol\'ogico
(FONDECYT) Grant No.~1240746, ANID Anillo Project ATE250003, and ANID Millennium
Science Initiative Program ICN17\_012. N.J.C. acknowledges support from the Fonds de la Recherche Scientifique–FNRS (Belgium) under Grant No. T.0060.26 as well as project CHEQS within the Excellence of Science (EOS) program.
\end{acknowledgments}

\appendix

\section{Counterexamples to relation (\ref{eq:hjc})}
\label{app:counter}

Here we give explicit states that violate relation \eqref{eq:hjc}. We write $F(\rho)=h(x)+h(p)-I_G(\gamma)$, so that relation \eqref{eq:hjc} reads
$F\ge\lnpe$. For each state, we use
the mixture bound \eqref{eq:mixbound} to bound the marginal entropies from above and the
law of total covariance to obtain the covariance matrix. The first example is worked out
in full, and the others are outlined.

Table~\ref{tab:counter} summarizes the examples. Every one violates relation
\eqref{eq:hjc}. All but the squeezed mixture have $\delta_-=\frac12$, up to exponentially
small terms, so that $G(\delta_-)=L(\gamma)=0$ and relation \eqref{eq:conj} reduces to the
BBM relation, which is proven.  The squeezed mixture has
$\delta_-=\frac14$ and $G(\delta_-)=\ln\frac54$, while $P=\ln[1+1/(4+8t^2)]$ tends to zero,
so that the gap $g$ tends to the largest value allowed by Eq.~\eqref{eq:lnfivequarters}.
None of the counterexamples to
relation \eqref{eq:hjc} thus comes close to violating relation \eqref{eq:conj}: each is covered, up to exponentially small terms, either by
the BBM relation or by concavity.

 \begin{table}[t]
    \caption{The examples of Appendix~\ref{app:counter}: smallest balanced variance
    $\delta_-$, conjectured and proven correction terms $G(\delta_-)$ and $L(\gamma)$, their
    gap $g$, and an upper bound $\bar F$ on $F-\lnpe$, which is negative when relation
    \eqref{eq:hjc} is violated. The sign $\simeq$ marks exponentially small corrections. The first three states are at
   $t=4$, the last two at $\lambda=10^{-3}$ and $n_c=1$.}
    \label{tab:counter}
    \begin{ruledtabular}
    \begin{tabular}{lccccc}
    State & $\delta_-$ & $G$ & $L$ & $g$ & $\bar F$\\
    \hline
    $\rho_t$, Eq.~\eqref{eq:rhot} & $\frac12$ & $0$ & $0$ & $0$ & $-0.023$\\
    squeezed mixture & $\frac14$ & $0.223$ & $0.008$ & $0.216$ & $-0.146$\\
    cat $\ket{\psi_t}$ & $\simeq\frac12$ & $\sim10^{-25}$ & $0$ & $\sim10^{-25}$ & $-0.023$\\
    $\rho_{\lambda,t}$, Eq.~\eqref{eq:outlier} & $\frac12$ & $0$ & $0$ & $0$ & $-0.278$\\
    $\ket{\psi_{\lambda,t}}$, Eq.~\eqref{eq:vacbump} & $\simeq\frac12$ & $\simeq0$ & $0$ & $\simeq0$ & $-0.278$\\
    \end{tabular}
    \end{ruledtabular}
    \end{table}

\subsection{A mixture of two coherent states}
\label{app:mixed}

Let $\ket\beta$ be a coherent state with $\beta=t(1+i)/\sqrt2$, so that
$\expval{\hat x}=\expval{\hat p}=t$, and let
\begin{equation}
\rho_t=\tfrac12\big(\ket\beta\bra\beta+\ket{-\beta}\bra{-\beta}\big),
\qquad \expval{\hat n}=t^2 .
\label{eq:rhot}
\end{equation}
The marginal distribution of the position is $P(x)=\frac12[f_+(x)+f_-(x)]$, where
\begin{equation}
f_\pm(x)=\frac1{\sqrt\pi}\,e^{-(x\mp t)^2},
\end{equation}
are normalized Gaussians
of variance $\frac12$ centered at $\pm t$. The momentum marginal $P(p)$ has the same form.
Each Gaussian of
variance $\frac12$ has entropy $\frac12\lnpe$, and the weights $(\frac12,\frac12)$ have
entropy $\ln2$, so that by \eqref{eq:mixbound} $h(x),h(p)\le\frac12\lnpe+\ln2$.

Each coherent state has covariance $\frac12I$, with $I$ the $2\times2$ identity matrix. The means
$\pm(t,t)$ occur with weights $\frac12$ and average to zero, so that their variances and
their covariance are all equal to the average of $(\pm t)^2$, which is $t^2$. Thus
\begin{equation}
\gamma=\frac12I+t^2\begin{pmatrix}1&1\\1&1\end{pmatrix},
\end{equation}
that is, $\sigma_x^2=\sigma_p^2=\frac12+t^2$, $\sigma_{xp}=t^2$ and $\det\gamma=\frac14+t^2$.
The covariance ellipse of $\rho_t$ is shown in Fig.~\ref{fig:ellipses}(a).
Inserting these into \eqref{eq:hjc} gives
\begin{equation}
F(\rho_t)-\lnpe\le2\ln2-\frac12\ln\dfrac{(\frac12+t^2)^2}{\frac14+t^2}.
\label{eq:mixedF}
\end{equation}
The right side equals $-0.023$ at $t=4$ and $-0.238$ at $t=5$. It vanishes at
$t^2=\frac12(15+\sqrt{240})=15.246$ and decreases like $-\ln t$ for large $t$.

Replacing the coherent states in $\rho_t$ by pure states with variances $\frac14$ along
the antidiagonal and $1$ along the diagonal [Fig.~\ref{fig:ellipses}(b)] enlarges the
violation. The same steps give $\sigma_x^2=\sigma_p^2=\frac58+t^2$,
$\sigma_{xp}=\frac38+t^2$, $\det\gamma=\frac14(1+2t^2)$ and
$h(x),h(p)\le\frac12\ln(\frac54\pi e)+\ln2$, so that
\begin{equation}
F-\lnpe\le\ln\frac54+2\ln2-\frac12\ln\frac{4(\frac58+t^2)^2}{1+2t^2},
\label{eq:sqF}
\end{equation}
which equals $-0.146$ at $t=4$.

Both mixtures satisfy relation \eqref{eq:conj}, as every mixture of Gaussian states must. Numerical values are give in Table \ref{tab:counter} for $t=4$.
    
\subsection{A cat state along the diagonal}
\label{app:cat}

Let
\begin{equation}
\ket{\psi_t}=N_t\big(\ket\beta+\ket{-\beta}\big),\qquad N_t=\frac1{\sqrt{2(1+e^{-2t^2})}},
\end{equation}
with the same $\beta=t(1+i)/\sqrt2$, that is, an even cat state whose two components lie on
the diagonal of phase space. From $\expval{\hat a^2}=\beta^2=it^2$ and
$\expval{\hat a\dg\hat a}=t^2\tanh t^2$ we obtain $\sigma_x^2=\sigma_p^2=S$, with
$S=\frac12+t^2\tanh t^2$, and $\sigma_{xp}=t^2$, so that $\det\gamma=S^2-t^4$.

The position marginal is $Q=2N_t^2[P+\mathrm{Re}(\phi_+^*\phi_-)]$, with $P$ the
marginal of Appendix~\ref{app:mixed} and $\phi_\pm(x)=\braket{x}{\pm\beta}$. The relative
entropy of $Q$ with respect to $P$ is nonnegative \cite{CoverThomas2006},
so $h(x)\le-\int Q\ln P\,\dd x$. Since $-\ln P>0$, bounding the interference term by
$\sqrt{f_+f_-}=\pi^{-1/2}e^{-t^2}e^{-x^2}$, and $-\ln P$ by
$-\frac12\ln f_+-\frac12\ln f_-=\frac12\ln\pi+x^2+t^2$, gives
$h(x)\le\frac12\lnpe+\ln2+\varepsilon(t)$, with
\begin{equation}
\varepsilon(t)=e^{-t^2}\big(t^2+\tfrac12\lnpe\big),
\label{eq:gibbs}
\end{equation}
and the same bound holds for $h(p)$. Inserting the entropies and the moments into \eqref{eq:hjc} gives
\begin{equation}
F(\psi_t)-\lnpe\le2\ln2+2\varepsilon(t)-\frac12\ln\frac{S^2}{S^2-t^4},
\label{eq:catF}
\end{equation}
which differs from the bound \eqref{eq:mixedF} for the mixed state only by terms that
vanish like $t^2e^{-t^2}$. At $t=4$ ($\expval{\hat n}=16$) the bound equals $-0.023$,
and the violation again grows like $\ln t$. For this state
$\delta_-=S-t^2=\frac12-t^2(1-\tanh t^2)$, so that $G(\delta_-)\simeq2[t^2(1-\tanh t^2)]^2\simeq8t^4e^{-4t^2}$, which is
$3\times10^{-25}$ at $t=4$. Since $P<0$ and $L=0$ here, relation \eqref{eq:conj} is
proven for this state up to this amount (see Table \ref{tab:counter}).

\subsection{Low photon number}
\label{app:low}

A violation of
relation \eqref{eq:hjc} does not require a large mean photon number, as in the examples above, but rather a wide photon number
distribution. Consider the vacuum state mixed with a single
distant coherent state of small weight $\lambda$,
\begin{equation}
\rho_{\lambda,t}=(1-\lambda)\ket0\bra0+\lambda\ket\beta\bra\beta,
\qquad\beta=t(1+i)/\sqrt2,
\label{eq:outlier}
\end{equation}
so that the second component is centered at $(x,p)=(t,t)$. The argument of
Appendix~\ref{app:mixed} applies with two changes. First, the weights are now
$(1-\lambda,\lambda)$, and the mixture bound \eqref{eq:mixbound} gives
$h(x),h(p)\le\frac12\lnpe+H(\lambda)$, with
$H(\lambda)=-\lambda\ln\lambda-(1-\lambda)\ln(1-\lambda)$. Second, the covariance of the means is different. The
vacuum component, with weight $1-\lambda$, has mean $(\bar x,\bar p)=(0,0)$, and the
coherent component, with weight $\lambda$, has mean $(t,t)$. Averaging over the components gives
$\expval{\bar x}=\expval{\bar p}=\lambda t$ and
$\expval{\bar x^2}=\expval{\bar p^2}=\expval{\bar x\bar p}=\lambda t^2$, so that the two
variances and the covariance of the means are all equal to
$\lambda t^2-(\lambda t)^2=\lambda(1-\lambda)t^2$. Adding the covariance $\frac12I$ of each
component, the law of total covariance gives
\begin{equation}
\gamma=\frac12I+n_c\begin{pmatrix}1&1\\1&1\end{pmatrix},\qquad n_c=\lambda(1-\lambda)t^2 ,
\label{eq:nc}
\end{equation}
that is, $\sigma_x^2=\sigma_p^2=\frac12+n_c$, $\sigma_{xp}=n_c$ and
$\det\gamma=\frac14+n_c$. Inserting these into \eqref{eq:hjc}, we obtain
\begin{equation}
F-\lnpe\le2H(\lambda)-\frac12\ln\Big(1+\frac{n_c^2}{\frac14+n_c}\Big).
\label{eq:lowF}
\end{equation}
The parameter
$n_c=\tfrac12\big(\sigma_x^2+\sigma_p^2-1\big)=\expval{\hat a\dg\hat a}-|\expval{\hat a}|^2$
is the mean photon number of the state after it is displaced to the origin, and it
vanishes only for coherent states. A displacement changes the mean photon number
$\expval{\hat n}=n_c+|\expval{\hat a}|^2$ but not $F$. A violation at a given $n_c$
therefore gives violations at every mean photon number $\expval{\hat n}\ge n_c$. For the state \eqref{eq:outlier}, $\expval{\hat n}=\lambda t^2=n_c/(1-\lambda)$.
The first term on the right depends only on the weight $\lambda$, and the second only on
$n_c$. At fixed $n_c$, Eq.~\eqref{eq:nc} relates the weight to the distance,
$\lambda\approx n_c/t^2$ for a distant component. Moving the component away while reducing
its weight as $1/t^2$ thus leaves the covariance matrix and the energy unchanged, whereas
the entropy cost $2H(\lambda)$ tends to zero. For every $n_c>0$, the right side of \eqref{eq:lowF} is
therefore negative when $t$ is large enough. For $n_c=1$, for example,
the second term equals $-0.294$, and the bound is negative for $\lambda<0.034$, which
corresponds to $t>5.6$. Smaller values of $n_c$ require a rarer and more distant component:
for $n_c=0.1$ the bound is negative for $\lambda<8.8\times10^{-4}$, or $t>10.7$.
This mixture has $\delta_-=\frac12$, so that relation \eqref{eq:conj} reduces to the BBM
relation. For $\lambda=10^{-3}$ and $n_c=1$, $0\le h(x)+h(p)-\lnpe\le0.016$, while $I_G(\gamma)=0.29$.

The same holds for pure states. Replacing the mixture \eqref{eq:outlier} by the
superposition
\begin{equation}
\ket{\psi_{\lambda,t}}=\mathcal N^{-1/2}\big(\sqrt{1-\lambda}\,\ket0+\sqrt\lambda\,\ket\beta\big) ,
\label{eq:vacbump}
\end{equation}
with the same $\beta$ and $\mathcal N=1+2\sqrt{\lambda(1-\lambda)}\,e^{-t^2/2}$, since
$\braket0\beta=e^{-t^2/2}$, changes the second moments and the marginal distributions only by
interference terms, which are exponentially small in $t^2$, as for the cat state of
Appendix~\ref{app:cat}. The relevant moments are
$\expval{\hat a}=\xi\beta$, $\expval{\hat a^2}=\xi\beta^2$ and
$\expval{\hat a\dg\hat a}=\lambda t^2/\mathcal N$, with
\begin{equation}
\xi=\frac{\lambda+\sqrt{\lambda(1-\lambda)}\,e^{-t^2/2}}{\mathcal N}.
\end{equation}
With $\beta^2=it^2$ we obtain $\sigma_x^2=\sigma_p^2=\Sigma$ and $\sigma_{xp}=c$, where
\begin{equation}
\Sigma=\frac12+t^2\Big(\frac\lambda{\mathcal N}-\xi^2\Big),\qquad c=t^2(\xi-\xi^2).
\end{equation}

For the entropies, we proceed as for the cat state, with $P=(1-\lambda)f_0+\lambda f_t$,
where $f_0$ and $f_t$ are normalized Gaussians of variance $\frac12$ centered at $0$ and $t$.
Bounding $-\ln P$ by $\frac12\ln\pi+\min[x^2-\ln(1-\lambda),(x-t)^2-\ln\lambda]$ and the
interference term by $2\sqrt{\lambda(1-\lambda)}\sqrt{f_0f_t}$ gives
$h(x)\le\frac12\lnpe+H(\lambda)+\eta_\lambda(t)$, with
\begin{equation}
\eta_\lambda(t)=2\sqrt{\lambda(1-\lambda)}\,e^{-t^2/4}
\Big(\frac12\lnpe+\frac{t^2}4+\frac12\ln\frac1{\lambda(1-\lambda)}\Big),
\end{equation}
and the same bound holds for $h(p)$. Hence
\begin{equation}
F(\psi_{\lambda,t})-\lnpe\le2H(\lambda)+2\eta_\lambda(t)-\frac12\ln\frac{\Sigma^2}{\Sigma^2-c^2}.
\label{eq:vacbumpF}
\end{equation}
Along $t^2=n_c/[\lambda(1-\lambda)]$ with $\lambda\to0$, $\eta_\lambda(t)\to0$ because
$e^{-t^2/4}$ decays faster than any power of $\lambda$, $H(\lambda)\to0$, $\xi\to\lambda$,
$\Sigma\to\frac12+n_c$ and $c\to n_c$. The right side of \eqref{eq:vacbumpF} then tends to
$-\frac12\ln[1+n_c^2/(\frac14+n_c)]$, the limit of \eqref{eq:lowF}, while
$\ket{\psi_{\lambda,t}}$ tends to the vacuum in norm, since its distance to the vacuum is of
order $\sqrt\lambda$. Relation \eqref{eq:hjc} is thus violated at every $n_c>0$ by pure
states arbitrarily close to the vacuum. For $\lambda=10^{-3}$ the bound \eqref{eq:vacbumpF}
gives $F-\lnpe\le-0.027$, $-0.128$, $-0.278$ and $-0.495$ at $n_c=0.2$, $0.5$, $1$ and $2$,
the same values as the bound \eqref{eq:lowF} for the mixture to this accuracy. 
\section{Numerical methods}
\label{app:methods}

For family (i) of Sec.~\ref{sec:numerics}, the wave function and its Fourier transform are sums
of two Gaussian functions in closed form. We scanned squeezed-quadrature variances $e^{-2r}/2$
from $0.02$ to $\frac12$, $0<t\le4$ and $0\le\varphi<2\pi$, about $2.5\times10^4$ states in all,
of which a subset is shown in Fig.~\ref{fig:numerics}. For the other families, the squeezing maps
the quadratures onto rescaled rotated quadratures,
\begin{equation}
\hat S_r\dg\hat x\,\hat S_r=\ell\,\hat X_{\theta_r},\qquad
\hat S_r\dg\hat p\,\hat S_r=\ell\,\hat X_{\pi/2-\theta_r},
\end{equation}
with $\ell=\sqrt{\cosh2r}$, $\tan\theta_r=\tanh r$, and $\hat X_\theta$ the rotated quadrature
of Sec.~\ref{sec:delta}. For $\ket\phi=\sum_nc_n\ket n$, the $x$ marginal of
$\hat S_r\ket\phi$ is therefore
\begin{equation}
P_x(x)=\frac1\ell\,P_{\theta_r}\Big(\frac x\ell\Big),\qquad
P_\theta(x)=\Big|\sum_nc_ne^{-in\theta}\psi_n(x)\Big|^2,
\end{equation}
with $\psi_n(x)=\braket{x}{n}$ the number-state wave functions, so that
$h(x)=h(X_{\theta_r})+\ln\ell$ in the state $\ket\phi$, and similarly for $p$ with
$\theta_r\to\pi/2-\theta_r$. All entropies were then obtained by the trapezoid rule on grids of
several thousand points, and the covariance matrices in closed form (family (i)) or from the
moments of the Fock amplitudes. For family (i), an independent calculation in a truncated Fock
basis and grids of twice the resolution agree to better than $10^{-8}$. For the others, the grids
reproduce the variances obtained from the Fock amplitudes to $10^{-14}$, and the vanishing margin
of squeezed vacua to $10^{-12}$.

Family (ii) has $0\le r\le2$, $0.05\le c\le4$ and $0\le\varphi<2\pi$, and family (iii) has $26$
values of $r$ in $[0,2.5]$. Of the random states of family (iv), 600 have Fock amplitudes
$c_n=z_nq^n$, with $z_n$ independent complex Gaussian numbers and $q$ uniform in $[0.2,1]$, and
400 are close to the squeezed vacuum, with $c_0=1$ and $c_n=\epsilon z_nq^n$ for $n\ge1$, $q$
uniform in $[0.3,1]$ and $\epsilon$ between $0.03$ and $0.3$. The squeezing $r$ is uniform in
$[0,2.2]$.

For the local test of Sec.~\ref{sec:numerics} we used the states
\begin{equation}
\hat S_r\,\frac{\ket0+\epsilon\ket v}{\sqrt{1+\epsilon^2}},
\end{equation}
with $\ket v$ a normalized superposition of $\ket1,\dots,\ket{16}$. Their fidelity with the
squeezed vacuum is $\mathcal F=1/(1+\epsilon^2)$, and to second order in $\epsilon$ the margin
is $m=\kappa(v)(1-\mathcal F)$, with $\kappa$ a quadratic form in the 32 real amplitudes of
$\ket v$. We computed this form by finite differences for eight values of $r$ between $0.05$ and
$2$ ($\delta_-$ between $0.45$ and $0.009$) and diagonalized it. Its four zero eigenvalues
correspond to $\ket1$, $i\ket1$, $\ket2$ and $i\ket2$, which displace or squeeze the state, and
the smallest of the others is $4.0$. For relation \eqref{eq:hjc} the corresponding value is
$2.0$. At the coherent state ($r=0$), where $G$ is not twice differentiable, we evaluated $m$ for 2000
random $\ket v$ at $\epsilon=0.1$, $0.03$ and $0.01$, and found $\kappa\ge4.1$.

The unconstrained minimization of $m$ used 80 random starting points, half of them close to a
squeezed vacuum. The constrained minimization used 40 random starting points for each value of
$g_{\min}$, with the constraint imposed by a quadratic penalty on $g_{\min}-g$, and only runs
that ended with $g\ge0.98\,g_{\min}$ were kept (between 37 and 40 of the 40 for each value).

For the counterexamples to the Wigner entropy conjecture, we used that relations \eqref{eq:hjc}
and \eqref{eq:conj} are invariant under displacements and under the rescaling $x\to ax$,
$p\to p/a$, so that the Gaussian unitary orbit of a state reduces to the choice of the two
quadratures $\hat X_\alpha$ and $\hat X_\beta$ that become $\hat x$ and $\hat p$. We minimized
over $(\alpha,\beta)$ on a grid with $\beta-\alpha$ down to $10^{-7}$.

%\bibliographystyle{apsrev4-2}
%\bibliography{hjc_eur}
%apsrev4-2.bst 2019-01-14 (MD) hand-edited version of apsrev4-1.bst
%Control: key (0)
%Control: author (72) initials jnrlst
%Control: editor formatted (1) identically to author
%Control: production of article title (-1) disabled
%Control: page (0) single
%Control: year (1) truncated
%Control: production of eprint (0) enabled
%

\end{document}